\documentclass[twocolumn]{article}

\usepackage[english]{babel}
\usepackage[T1]{fontenc}
\usepackage[utf8]{inputenc}
\usepackage{authblk}

\usepackage[letterpaper,top=2cm,bottom=2cm,left=2cm,right=2cm,marginparwidth=1.75cm]{geometry}

\usepackage{amsmath}
\usepackage{amssymb}
\usepackage{bbm}
\usepackage{graphicx}
\usepackage[colorlinks=true, allcolors=blue]{hyperref}
\usepackage{tikz}
\usetikzlibrary{arrows.meta,positioning,shapes.geometric,calc,fit,backgrounds}
\usepackage{xcolor}
\usepackage{listings}
\usepackage{booktabs}
\usepackage{multirow}
\usepackage{float}

\lstdefinestyle{promptstyle}{
    basicstyle=\ttfamily\scriptsize,
    frame=single,
    framesep=5pt,
    rulecolor=\color{black!35},
    backgroundcolor=\color{black!2},
    columns=fullflexible,
    keepspaces=true,
    breaklines=true,
    breakindent=2em,
    showstringspaces=false,
    moredelim=[s][\color{blue!65}\ttfamily]{<}{>},
    moredelim=[l][\color{black!45}\itshape]{\#\ },
    emphstyle=\bfseries,
}

\title{AMIS: Advanced Metadata Intelligent System}

\author[1]{Ala Eddine Laouir}
\author[2]{Fatiha Idmhand}
\author[3]{Sabine Loudcher}
\author[4]{Mélanie Bouland}
\author[1]{Andrés Echavarría Peláez}
\author[5]{Ioana Galleron}
\author[1]{Ameni Guizani}
\author[6]{Roxana Patras}

\author[6]{Constantin Rachita}
\author[7]{Simone Rebora}
\author[8]{Amelia Sanz}
\date{}

\affil[1]{CNRS, AMIS, Consortium-HN ARIANE, France}
\affil[2]{Institut des Textes et Manuscrits Modernes, UMR 8132, Université de Poitiers, France}
\affil[3]{ERIC, Université Lyon 2, France}
\affil[4]{CNRS, Consortium-HN ARIANE, France}
\affil[5]{LATTICE, UMR 8094, Université Sorbonne Nouvelle, France}
\affil[6]{Universitatea ``Alexandru Ioan Cuza'', Iaşi, Romania}
\affil[7]{University of Verona, Verona, Italy}
\affil[8]{Grupo de Investigación LEETHI, Universidad Complutense de Madrid, Spain}

\begin{document}

\twocolumn[
\begin{@twocolumnfalse}
\maketitle
\begin{abstract}
\noindent
A key step in ensuring that a document is findable on the Web, in accordance with the FAIR principles, is
to describe it using rich metadata. In the field of digital humanities, producing such descriptions remains
largely manual and time consuming. Existing work on automating this task treats the target vocabulary as an
output schema to be filled, and assumes that the document contains the metadata to be extracted, an
assumption that holds for scientific articles but rarely for literary and historical objects.
To address these challenges, we present AMIS (Advanced Metadata Intelligent System), an LLM-based assistant
designed to help humanities researchers create rich metadata. AMIS builds on the CAO\_CRM ontology, and
uses it  as the structure of the reasoning itself:
the formal definition of each semantic entity, its properties and the chronological order of the life cycle
it describes determine what the language model is asked, in which order, and with what context. AMIS keeps
the human in the loop, so that every decision remains with the user, and incorporates various RAG
mechanisms to facilitate metadata enrichment from external sources. Experiments show that AMIS, with a
small open-weight model, is able to reach 90.4\% accuracy.
\end{abstract}

\vspace{0.5em}
\begin{center}
\begin{minipage}{0.86\textwidth}
\end{minipage}
\end{center}

\vspace{1em}
\end{@twocolumnfalse}
]

\section{Introduction}\label{sec:intro}
Research in the humanities rests on textual material produced decades or centuries ago, and
previous studies~\cite{deng2017data} have shown that researchers spend between 25\% and 98\% of their working time searching for information
contained in documents. What makes this even more challenging is that documents are dispersed across institutions,
catalogued in incompatible ways, and often not described at all.

\begin{figure*}[!t]
\centering
\begin{tikzpicture}[
    font=\small, x=1mm, y=1mm,
    wfbox/.style={draw=black!55, fill=black!5, rounded corners=2.5pt, align=center,
                 minimum width=30mm, minimum height=13mm, inner sep=3pt},
    arr/.style={-{Stealth[length=3mm,width=2.6mm]}, line width=1.1pt, draw=black!65},
    prob/.style={-{Stealth[length=2.6mm,width=2.4mm]}, line width=1.1pt, draw=red!75!black},
    plabel/.style={text=red!75!black, align=center, font=\small},
]
\node[wfbox, minimum width=12mm] (arch) at (0,0) {\footnotesize archive};
\node[wfbox, right=9mm of arch] (dig) {Collection and\\digitization\\of archives};
\node[wfbox, right=9mm of dig] (model) {Define the\\semantic model};
\node[wfbox, right=9mm of model] (enrich) {Enrich with\\metadata};
\node[wfbox, right=9mm of enrich] (pub) {Publish the data\\on the web};

\draw[arr] (arch) -- (dig);
\draw[arr] (dig) -- (model);
\draw[arr] (model) -- (enrich);
\draw[arr] (enrich) -- (pub);

\draw[prob] (model.south) -- ++(0,-7);
\node[plabel, below=8mm of model.south, anchor=north] {There is no standard\\vocabulary};
\draw[prob] (enrich.south) -- ++(0,-7);
\node[plabel, below=8mm of enrich.south, anchor=north] {Manual, tedious and\\prone to errors};
\end{tikzpicture}
\caption{The digitisation workflow of a humanities archive. The two steps that concentrate the effort are
also the two that are unresolved: no standard vocabulary describes literary objects adequately, and the
metadata enrichment that follows is manual and error-prone.}
\label{fig:workflow}
\end{figure*}
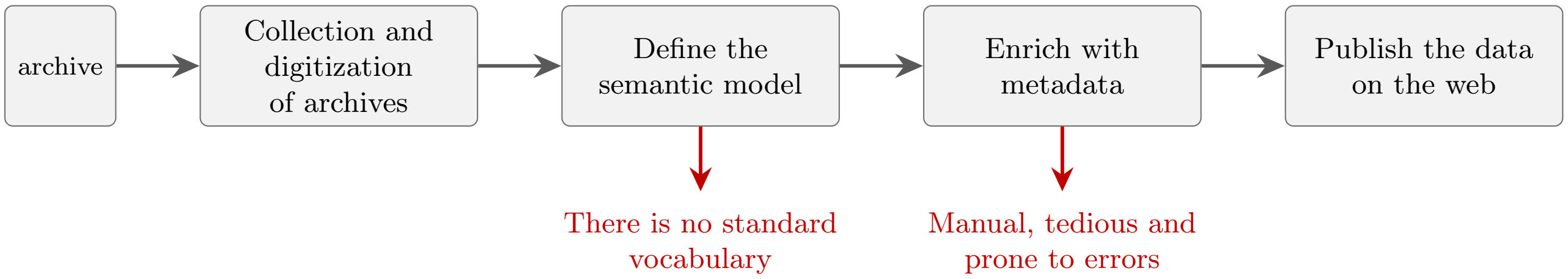

The FAIR principles~\cite{wilkinson2016fair} (Findable, Accessible, Interoperable, Reusable) are the response the research
community has adopted, and they are now being implemented by libraries, archives and research centres.
 Numerous research projects and teams are dedicated to digitising archives, following a pipeline illustrated in Figure~\ref{fig:workflow}:
 the archive is collected and
scanned, a semantic model is chosen, each document is described with metadata according to that model, and
the result is published on an online platform such as \textit{nakala.fr}\footnote{\href{nakala.fr}{nakala.fr}}. 
What makes a digitised corpus usable is not the scan but the description attached to it:
a researcher does not search documents by their scans, but by the metadata attached to them.
The quality of that description is therefore crucial to achieving concrete compliance with the FAIR principles.

Two steps of this pipeline are where the effort concentrates, and both are problematic.

\textbf{Choosing the semantic model.} There is no single standard vocabulary for describing literary
objects. Most platforms~\cite{cat_opidor,dariah_de,isidore,zenodo,clarin,europeana,odsas,omeka_s,tei_publisher} fall back on Dublin Core~\cite{dcterms} or the XML-TEI~\cite{tei} header, which are easy to adopt but
describe a document as a resource, but do not distinguish what belongs to the
intellectual \emph{work}, to a given \emph{edition}, and so on. The context in which a document was produced, which is
precisely what a humanities researcher needs, cannot be expressed. Richer models exist 
\cite{bibframe,bibo,cidoccrm,crmdig,dracor,fabio,lrmoo,postdata_ontology}, but different teams
adopt different vocabularies, which produces heterogeneous archives and works against the interoperability that
FAIR requires.

\textbf{Enriching with metadata.} This step is manual, tedious and error-prone. Research teams spend up to
80\% of the digitisation effort on metadata creation. A document
rarely states its own edition, its author's dates, or the history of the copy in hand, so the cataloguer
must consult external records in archives or online databases to obtain the necessary information.
At several hours per document, the task becomes costly, which affects the quality and limits the richness of the descriptions.

Regarding the first challenge, proposing a new ontology is not enough:
it must be adopted by other teams to achieve interoperability,
and that requires either:
 i) convincing and cooperative work between institutions, since the adoption of a new ontology is not a trivial task; or
 ii) proposing a fully automatic pipeline that can be used by other teams to describe their documents with the new ontology. As for the second challenge, many solutions have been proposed to automate the process of metadata extraction
\cite{parscit,grobid,han2003svm,huang2015bilstmcrf,joshi2023bibliography} using classical machine learning algorithms.
 More recent solutions~\cite{alyafeai2025mole,hu2025digitallibraries,morejon2025automatic,busch2025exploring} rely on Large Language Models (LLMs),
but they all assume that the document contains the metadata to be extracted, which is frequently false, and they do not incorporate mechanisms for handling missing information.

\textbf{Our proposal.} We present AMIS, an LLM-based \textbf{assistant} that supports the researcher
during the digitisation process starting from the moment a document has been scanned until it is published.
AMIS addresses the first challenge by proposing a rich vocabulary based on CAO-CRM~\cite{caocrm} for describing literary objects,
and facilitates its adoption by other teams by providing an online tool\footnote{\href{amis.huma-num.fr}{amis.huma-num.fr}} that automates the process
of metadata creation and allows the researcher to export the result in a standard RDF format, ready for publication.

Additionally, AMIS addresses the second challenge in a more comprehensive way than previous work:
in our solution the ontology is not a target schema for the LLM to fill, but a guide that structures the reasoning of the model itself.
CAO-CRM~\cite{caocrm} describes the entire life cycle of a textual object, from the abstract work to the physical copy and the digital file.
AMIS uses that structure to decompose the extraction into a sequence of small, independently verifiable tasks,
 each of which is carried out in a context already constrained by the steps before it.
This deep integration of the ontology into the reasoning process of the LLM is what allows AMIS to achieve high-quality extraction even with
smaller open-weight models that an institution can deploy locally when its documents cannot be sent to a commercial API.
Furthermore, AMIS includes various mechanisms, such as web search and RAG, for handling metadata enrichment when the
 document itself does not contain all the necessary information.
The researcher retains control of the process, and every decision about what is finally recorded remains with them, while AMIS handles the costly part of the work:
reading the document, mapping its content onto the CAO-CRM entities, and searching external sources for missing information.
This human-in-the-loop system design allows the researcher to arbitrate on evidence rather than on trust, and also ensures that the final metadata is accurate and reliable,
since after its publication it will be used by researchers and institutions in their studies.
Human verification therefore remains crucial, and AMIS fully supports it.

We can summarise our contributions as follows:
\begin{itemize}
    \item \textbf{An ontology-guided reasoning strategy for LLMs.} The semantic definitions, the chronological order
    and the controlled vocabulary of CAO\_CRM are used to structure the extraction itself.

    \item \textbf{A human-in-the-loop approach to extraction and enrichment.} The researcher is presented with the metadata extracted from the document
    and the information retrieved from external sources, together with their provenance,
    and it is up to the researcher to arbitrate on evidence.
    \item \textbf{A standard retrieval layer designed to automate the search for relevant records,} combining a curated
    scholarly corpus with a web fallback.
    \item \textbf{A tool for humanities researchers.} A tool deployed and ready to use online,
    cutting the work time from hours to minutes per document, while being faithful to FAIR principles.
    \item \textbf{An experimental evaluation} over textual archives in several languages, assessing both
    extraction quality and the contribution of each component.
\end{itemize}

\textbf{Roadmap.} Section~\ref{sec:background} introduces the metadata vocabularies and the language-model
notions the paper relies on. Section~\ref{sec:related} reviews related work. Section~\ref{sec:approach}
presents AMIS: its overall workflow, the ontology-guided reasoning, the prompting strategy and the
retrieval layer. Section~\ref{sec:experiments} reports the experimental evaluation, and
Section~\ref{sec:conclusion} concludes.

\section{Background}\label{sec:background}
\subsection{Metadata Vocabulary}
\textbf{Metadata:} In the context of FAIR~\cite{wilkinson2016fair}, metadata is structured data attached to a resource
with the purpose of describing it and its content.
It also allows the resource to be identified uniquely, situated and retrieved without having to consult its content,
thus facilitating its findability. The vocabulary most widely used by digitisation
platforms, including repositories such as Nakala, is \textbf{Dublin Core} \cite{dcterms}. It provides a set of fifteen core elements:
\texttt{title}, \texttt{creator}, \texttt{subject}, \texttt{description}, \texttt{publisher},
\texttt{contributor}, \texttt{date}, \texttt{type}, \texttt{format}, \texttt{identifier},
\texttt{source}, \texttt{language}, \texttt{relation}, \texttt{coverage} and \texttt{rights}. Due to its
simplicity it was adopted by many solutions, but that simplicity is also its main limitation: literary objects
are more complex than what Dublin Core can express. For this reason, in our work we rely on a richer vocabulary.

\textbf{CAO\_CRM (Corpus Author Ontology CRM) ontology} \cite{caocrm}: it is built by pure composition of a selected subset of three
established standards, CIDOC-CRM~\cite{cidoccrm}, LRMoo~\cite{lrmoo} and CRMdig~\cite{crmdig}, and defines no class of its
own, which makes data described with it natively interoperable with existing cultural resource data on
the Web of Data. CAO\_CRM structures the description as a chronological progression of the various steps leading
to the creation of the literary object. The steps are chronologically ordered from the work to its successive material and digital forms:
\begin{itemize}
    \item \texttt{Work}: the intellectual creation itself, independent of the form in which it is expressed or published.
     It is linked to its original author.

\item \texttt{Manifestation}: the form in which a work is published
    or made available, such as a particular printed edition.

\item \texttt{Item}: an individual physical copy of a manifestation,
    such as a specific book held in a library or private collection.

\item \texttt{Digital\_Object}: a digital file associated with a
    manifestation. It can result either from digitising a physical object
    or from being created directly in digital form.
\end{itemize}
The metadata that may be associated with any of these semantic entities falls into four types:
\begin{itemize}
  \item \emph{characteristics}, which characterise the resource, such as identifiers, titles, dimensions, materials, formats and languages.
  \item \emph{processes}, which describe the actors, dates, places and activities that led to its existence
or transformation.
  \item \emph{status}, which covers applicable rights, preservation information and deposit location.
  \item \emph{relations}, which link it to the other resources of the model.
\end{itemize}

The event-centric and chronologically ordered
structure of CAO\_CRM is what AMIS exploits to guide the reasoning of the language model; further details are given in
Section~\ref{sec:approach}.

\subsection{Large Language Models}
\textbf{Large Language Models (LLMs)} are language models that use transformer-based neural
networks~\cite{vaswani2017attention} and deep learning algorithms~\cite{hadi2023llm}.
These models are pre-trained~\cite{jurafsky2026speech} on large amounts of textual
data~\cite{hadi2023llm}, which enables them to generate text and to perform diverse language-based
tasks with human-level performance~\cite{hadi2023llm}, including named entity recognition,
classification and summarisation. These are the tasks on which metadata extraction relies.

\textbf{Vision Language Models (VLMs)} extend this architecture so that a model can be prompted about
the visual content of a document page.
In our context, this capability is used by AMIS to handle image and PDF files and to apply OCR (Optical Character Recognition) to extract text.
It is also used to detect visual features that indicate whether a file
results from the digitisation of a physical object or is a born-digital document.

\textbf{Retrieval-Augmented Generation (RAG)} \cite{lewis2020rag}: instead of letting the LLM rely solely
on the knowledge stored during its initial training, the system provides the model with additional context
and knowledge relevant to the query or prompt. The external knowledge is retrieved from a local database, an API or the web.
RAG is used to improve generation with verifiable sources and to reduce hallucinations~\cite{lewis2020rag}.

Since the metadata required by CAO\_CRM is frequently absent from the document itself,
AMIS implements a RAG strategy to enhance metadata extraction and quality.

\section{Related work}\label{sec:related}
Several approaches have been proposed to automate metadata extraction. They can be broadly divided into
two categories: classical methods, developed before the emergence of LLMs, and more recent LLM-based
approaches.

\textbf{Classical extraction.} Early approaches relied mainly on machine learning techniques to identify
and classify bibliographic information in documents. These include support vector
machines~\cite{han2003svm}, conditional random fields~\cite{peng2006crf,parscit}, hierarchical
classifiers~\cite{day2007reference} and BiLSTM-CRFs~\cite{huang2015bilstmcrf}. Tools such as
GROBID~\cite{grobid} and Science Parse~\cite{scienceparse} build on these approaches and remain widely
used. Similar techniques have also been applied to bibliography extraction~\cite{joshi2023bibliography}
and keyword assignment~\cite{hulth2003keyword}. Despite their effectiveness, these methods generally
require labelled training data and are often designed for the relatively structured layouts of scientific
publications, limiting their applicability to heterogeneous heritage documents.

\textbf{LLM-based extraction.} More recently, LLMs have introduced new possibilities for metadata
extraction, relying primarily on prompts rather than task-specific training. Existing studies have
explored their use for DCAT-compatible metadata~\cite{busch2025exploring}, scientific
papers~\cite{alyafeai2025mole}, digital library
collections~\cite{hu2025digitallibraries,morejon2025automatic} and FAIR
dataspaces~\cite{arnold2024fairdataspaces}. Other works focus on specific metadata elements, such as
keyphrases~\cite{kong2023promptrank} and titles~\cite{mishra2021titlegen}, or address the processing of
documents exceeding the model's context window~\cite{sun2024laficmil,guo2021longt5}. Research in this area
mainly focuses on prompt design and model selection, with performance typically evaluated separately for
each metadata field. Other related challenges, including metadata quality~\cite{ochoa2009quality} and the
harmonisation of metadata across heterogeneous sources~\cite{christodoulakis2025gnomon}, have also
received attention.

\textbf{Positioning.} Two assumptions are shared across these past solutions. First, the target vocabulary
is treated as an output schema: the model is asked for a list of fields, and the structure of the
vocabulary plays no part in how the model arrives at them. Second, the document is assumed to contain the
metadata needed --- an assumption that holds for scholarly articles, whose headers carry their own
description, but fails for heritage material. AMIS differs from previous work on both counts. It uses the
ontology as the \emph{input} that structures the model's reasoning, decomposing extraction into typed,
chronologically ordered steps. It also treats enrichment from external sources as a fundamental part of
the process rather than a fallback, with the researcher arbitrating each proposal.

\section{Proposed approach}\label{sec:approach}
\subsection{Overview}
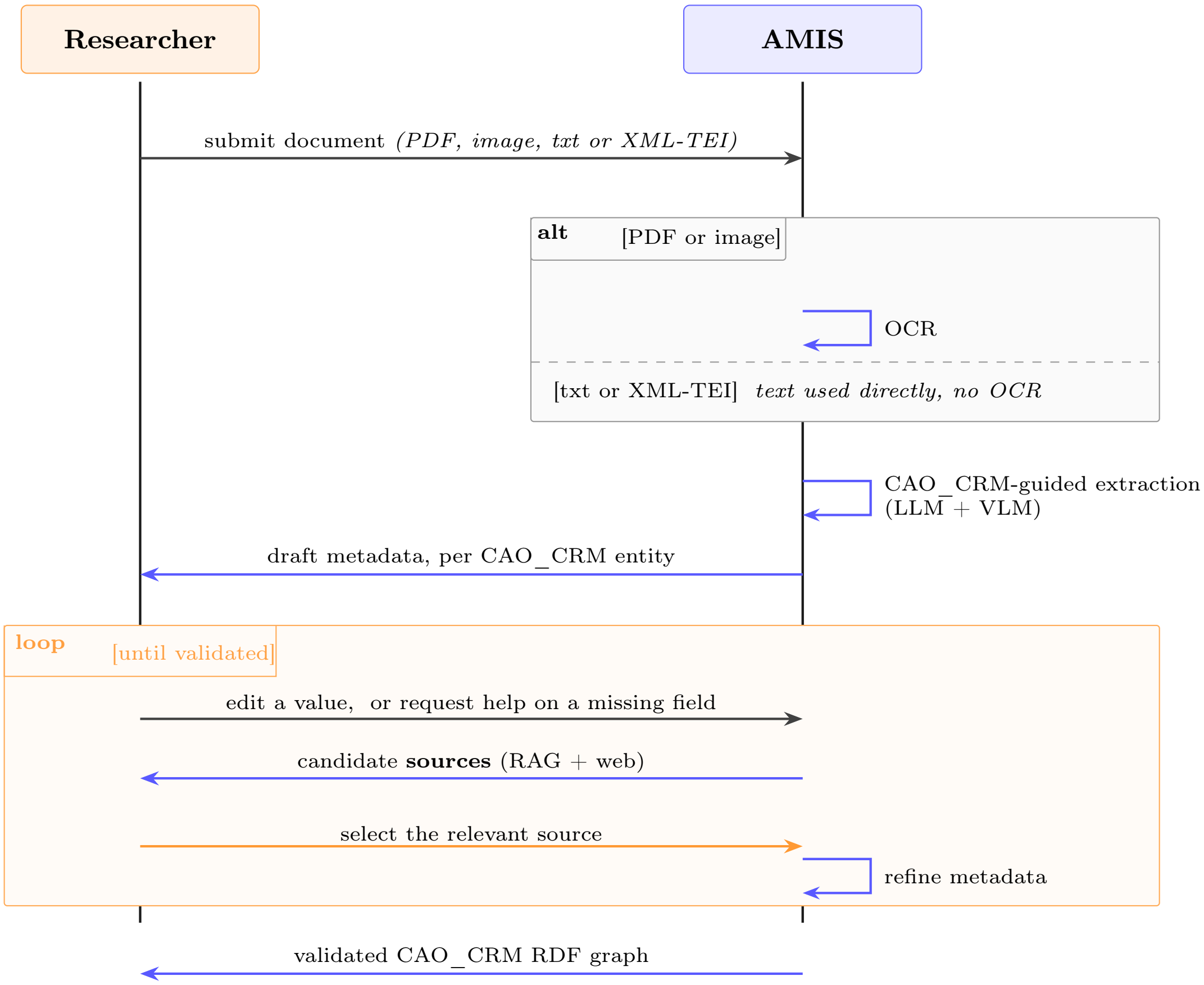
\begin{figure*}[!t]
\centering
\begin{tikzpicture}[
    font=\small, x=1mm, y=1mm,
    head/.style={draw, rounded corners=2pt, align=center, minimum width=28mm,
                 minimum height=8mm, inner sep=4pt},
    userhead/.style={head, fill=orange!10, draw=orange!70},
    amishead/.style={head, fill=blue!8, draw=blue!60},
    life/.style={draw=black!90, thick},
    msg/.style={-{Stealth[length=2.2mm]}, thick, draw=black!75},
    ret/.style={-{Stealth[length=2.2mm]}, thick, draw=blue!65},
    sel/.style={-{Stealth[length=2.2mm]}, thick, draw=orange!80},
    self/.style={-{Stealth[length=2mm]}, thick, draw=blue!65},
    lbl/.style={font=\scriptsize, inner sep=1.5pt},
    note/.style={font=\scriptsize\itshape, text=black!55, inner sep=1.5pt},
    frame/.style={draw=black!40, rounded corners=1pt},
    ftag/.style={font=\scriptsize\bfseries, anchor=north west, inner sep=2pt},
]
\def\U{0}\def\A{78}

\node[userhead] (U) at (\U,0) {\textbf{Researcher}};
\node[amishead] (A) at (\A,0) {\textbf{AMIS}};
\draw[life] (\U,-5) -- (\U,-104);
\draw[life] (\A,-5) -- (\A,-104);

\draw[msg] (\U,-14) -- node[lbl,above] {submit document \textit{(PDF, image, txt or XML-TEI)}} (\A,-14);

\draw[frame, fill=black!2] (46,-21) rectangle (120,-45);
\draw[frame] (46,-21) -- (46,-26) -- (76,-26) -- (76,-21);
\node[ftag] at (46,-21) {alt};
\node[lbl, anchor=west] at (56,-23.5) {[PDF or image]};
\draw[self] (\A,-32) -- (\A+8,-32) -- (\A+8,-36) -- (\A,-36);
\node[lbl, anchor=west] at (\A+9,-34) {OCR};
\draw[frame, dashed] (46,-38) -- (120,-38);
\node[lbl, anchor=west] at (48,-41.5) {[txt or XML-TEI]\ \ \textit{text used directly, no OCR}};

\draw[self] (\A,-52) -- (\A+8,-52) -- (\A+8,-56) -- (\A,-56);
\node[lbl, anchor=west, align=left] at (\A+9,-54) {CAO\_CRM-guided extraction\\(LLM + VLM)};

\draw[ret] (\A,-63) -- node[lbl,above] {draft metadata, per CAO\_CRM entity} (\U,-63);

\draw[draw=orange!65, rounded corners=1pt, fill=orange!3] (-16,-69) rectangle (120,-102);
\draw[draw=orange!65] (-16,-69) -- (-16,-75) -- (16,-75) -- (16,-69);
\node[ftag, text=orange!75] at (-15.5,-69.3) {loop};
\node[lbl, anchor=west, text=orange!75] at (-4,-72.4) {[until validated]};

\draw[msg] (\U,-80) -- node[lbl,above] {edit a value, \ or request help on a missing field} (\A,-80);
\draw[ret] (\A,-87) -- node[lbl,above] {candidate \textbf{sources} (RAG + web)} (\U,-87);
\draw[sel] (\U,-95) -- node[lbl,above] {select the relevant source} (\A,-95);
\draw[self] (\A,-96.5) -- (\A+8,-96.5) -- (\A+8,-100.5) -- (\A,-100.5);
\node[lbl, anchor=west] at (\A+9,-98.5) {refine metadata};

\draw[ret] (\A,-110) -- node[lbl,above] {validated CAO\_CRM RDF graph} (\U,-110);
\end{tikzpicture}
\caption{The exchange process between the researcher and AMIS.}
\label{fig:overview}
\end{figure*}

AMIS is designed as an \emph{assistant} rather than as an end-to-end automated extraction pipeline: it carries
out the costly analytical work, while the researcher retains every decision about what is finally recorded.
Figure~\ref{fig:overview} summarises the resulting exchange
between the researcher and the system.

\textbf{Input and normalisation.} The process starts when the researcher submits a document,
which can be a text, XML-TEI, image or PDF file, the latter being the typical format produced by digitisation workflows.
The following steps of AMIS require plain text, so for PDF and image files AMIS applies an OCR step to extract the text\footnote{Important: in the case of PDF files, it is up to the user to select which pages to consider for OCR.
Most of the relevant metadata is usually found in the first and/or last pages of a document.}.
Additionally, AMIS captures some metadata defined by CAO\_CRM about the Digital Object that can be read directly from the file: such as its format, size, checksum and creation date.

\textbf{Ontology-guided extraction.} Rather than asking the model for a flat list of fields, AMIS exploits the full semantics of the ontology
to carry out a structured reasoning process that treats the entities of the ontology separately and successively.
The text resulting from the previous step is therefore submitted to the LLM together with
prompts that state the task, the objective and the definition of the CAO\_CRM entity currently being
described. This step is detailed in Section~\ref{sec:reasoning}.

\textbf{Review and enrichment.} The metadata extracted in the previous step is used by AMIS to search for candidate external
sources that may be useful to complete the description of the document.
The researcher is presented with the draft metadata and the candidate sources, with two complementary actions available:
\begin{enumerate}
  \item The researcher may edit any value directly, correcting an error or filling a field.
  \item The researcher may choose one of the candidate sources and ask AMIS to rely on it to improve the metadata of a particular entity.
\end{enumerate}
The user is in control of all choices and decisions, which ensures control over the final metadata and over their provenance and justification.

\textbf{Iteration and output.} The cycle of review and refinement continues until the researcher
considers the description complete. The result is then exported as a CAO\_CRM-compliant RDF graph,
ready to be deposited on a publication platform. The researcher therefore intervenes at the points
where human judgement is required, namely arbitration and validation, while AMIS absorbs the analysis
of the text and the search for external evidence.

\subsection{Ontology-guided LLM reasoning}\label{sec:reasoning}
A straightforward way of using an LLM for metadata extraction is to submit the document together with
the list of target fields and to ask the model to fill them in a single pass.
The issue is that a flat list of field names carries almost no meaning, and the model may interpret the fields in ways that are inconsistent with the ontology.

In AMIS, the ontology is deeply integrated into the reasoning process, and CAO\_CRM plays four distinct roles to guide the model's reasoning:

\begin{figure*}[!t]
\centering
\begin{tikzpicture}[
    font=\small, x=1mm, y=1mm,
    ent/.style={draw, rounded corners=2pt, align=center, minimum width=34mm,
                minimum height=10mm, inner sep=3pt, fill=blue!6, draw=blue!55},
    obs/.style={ent, fill=black!5, draw=black!45},
    dec/.style={draw=orange!70, fill=orange!8, align=center, inner sep=4pt, rounded corners=2pt},
    ar/.style={-{Stealth[length=2.2mm]}, thick, draw=black!70},
    br/.style={-{Stealth[length=2.2mm]}, thick, draw=orange!75},
    lbl/.style={font=\scriptsize, inner sep=2pt},
    note/.style={font=\scriptsize\itshape, text=black!55, align=left, inner sep=2pt},
]

\node[obs] (d1) at (0,0) {\texttt{D1\_Digital\_Object}};
\node[note, anchor=west] at (20,0) {step 1, observed directly:\\ format, size, checksum, dates\\ read from the file};

\node[dec] (dec) at (0,-20) {VLM decision\\\footnotesize digitised or born-digital?};
\draw[ar] (d1) -- (dec);

\node[ent] (item) at (-32,-41) {\texttt{F5\_Item}};
\node[lbl, anchor=south east, text=orange!80] at (-10,-32) {digitised};
\node[note, anchor=north, text width=40mm, align=center] at (-32,-47.5) {via \texttt{D2\_Digitization\_Process}};
\draw[br] (dec) -| (item);

\node[lbl, anchor=south west, text=orange!80] at (10,-32) {born-digital};
\node[note, anchor=west, text width=46mm] at (18,-41) {via \texttt{D7\_Digital\_Machine\_Event};\\no physical item exists};

\node[ent] (man) at (0,-58) {\texttt{F3\_Manifestation}};
\draw[br] (item) |- (man);
\draw[br] (dec.east) -- ++(14,0) |- (man.east);

\node[ent] (expr) at (0,-75) {\texttt{F2\_Expression}};
\node[ent] (work) at (0,-92) {\texttt{F1\_Work}};
\draw[ar] (man) -- (expr);
\draw[ar] (expr) -- (work);

\node[note, anchor=west] at (20,-58) {edition, publisher,\\ scientific editor};
\node[note, anchor=west] at (20,-75) {language, writing system,\\ translator, abridger};
\node[note, anchor=west] at (20,-92) {original author,\\ moral rights};

\draw[-{Stealth[length=2mm]}, draw=black!40, thick] (-62,-4) -- (-62,-96);
\node[lbl, rotate=90, anchor=south, text=black!55] at (-64.5,-50) {AMIS traversal order};
\draw[{Stealth[length=2mm]}-, draw=black!40, thick] (-72,-4) -- (-72,-96);
\node[lbl, rotate=90, anchor=south, text=black!55] at (-74.5,-50) {CAO\_CRM chronological order};

\end{tikzpicture}
\caption{AMIS traversal path over the CAO\_CRM concepts.}
\label{fig:traversal}
\end{figure*}
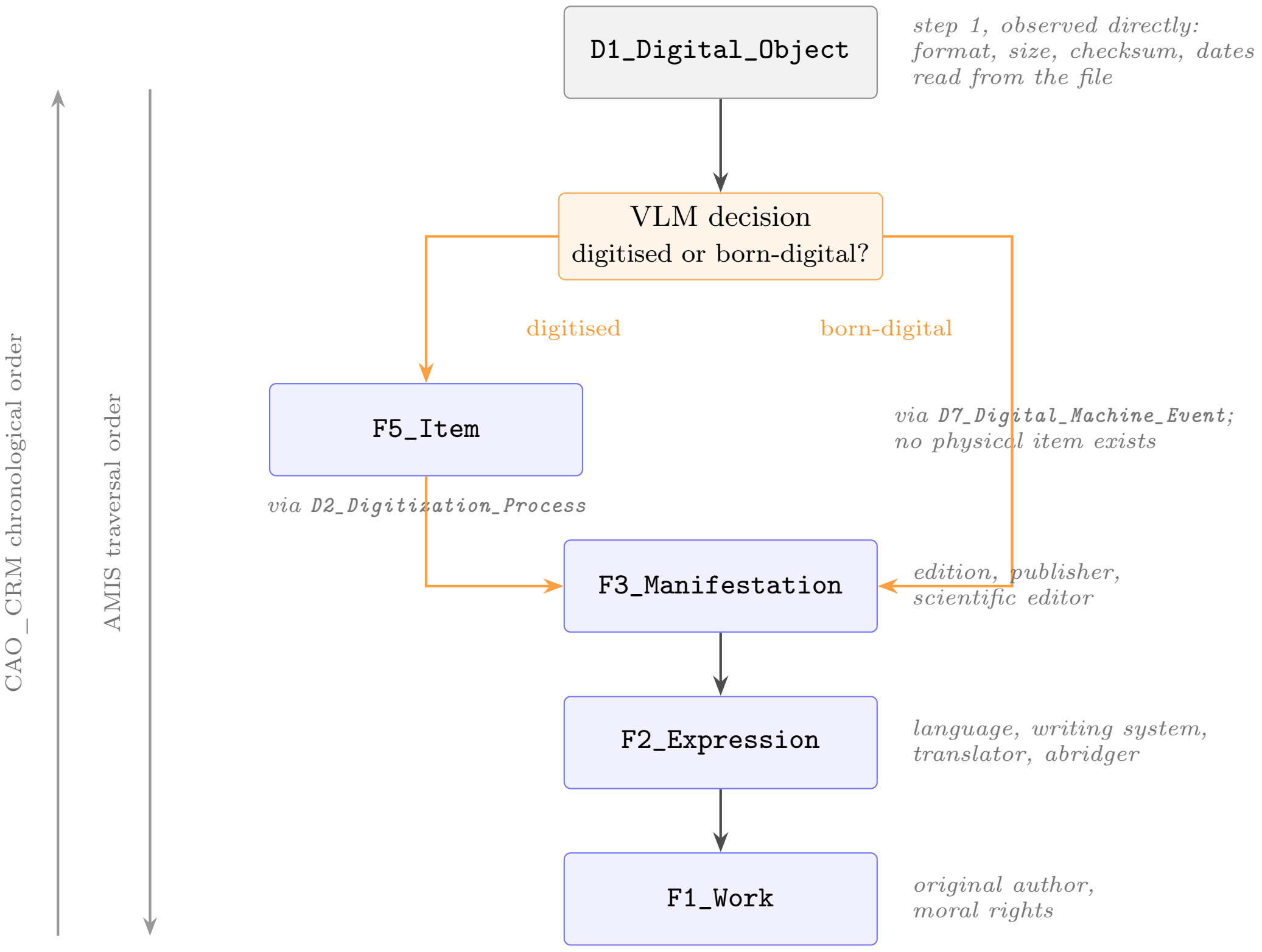

\begin{enumerate}
  \item \textbf{The ontology supplies the context.} Every CAO\_CRM class carries a formal definition, its properties, their domain and range, and a controlled vocabulary. AMIS injects this material into the prompt, so that the task becomes semantically unambiguous. In addition, the four
 categories of metadata per entity (characteristics, processes, status and relations) give the model an explicit grid on which to operate.
  \item \textbf{The ontology provides the structure.} Since each metadata element is attached to a semantic entity within a specific category, the extraction is decomposed into a sequence of small, well-delimited tasks.
In AMIS, there is one task per category for each semantic entity. This decomposition limits the confusion between different interpretations: for example, the same kind of information, such as a date, a name or a place, is requested for different semantic entities, each time with the definition that distinguishes
it from the others.
  \item \textbf{The ontology guides the order.} CAO\_CRM describes the entire life cycle of a textual object in chronological order, from the creation of the work to the production of its digital form. AMIS traverses
this process in the reverse direction, from what is observable to what must be inferred. Figure~\ref{fig:traversal} illustrates the traversal order of CAO\_CRM followed by AMIS. Starting by describing the digital object and then moving backwards, the context of each entity is constrained by the ones established before it.
Thus, at each step, the model has the maximum amount of evidence available to it, and any inconsistency can be detected. For instance, the date of a manifestation must be later than the date of the work's creation.
   \item \textbf{The ontology adapts the metadata to the document.} A digital document can be either a digitised version of a pre-existing physical object or a born-digital file, and CAO\_CRM
encodes this distinction explicitly. AMIS relies on both the context provided by the ontology and the textual and visual evidence found in the digital object to make the distinction before continuing the traversal.
 The branch taken then determines which entities are instantiated and in which order, as shown in Figure~\ref{fig:traversal}.

\end{enumerate}

Consequently, CAO\_CRM provides more than just a list of metadata elements:
it provides semantic definitions, a typed structure that constrains the task, and a reasoning path that the model follows step by step.
AMIS does not expect the LLM to provide a complete description in one shot; it rather views the model as an extraction and interpretation engine operating within these constraints.

\subsection{Retrieval: web search and local-corpus RAG}\label{sec:rag}
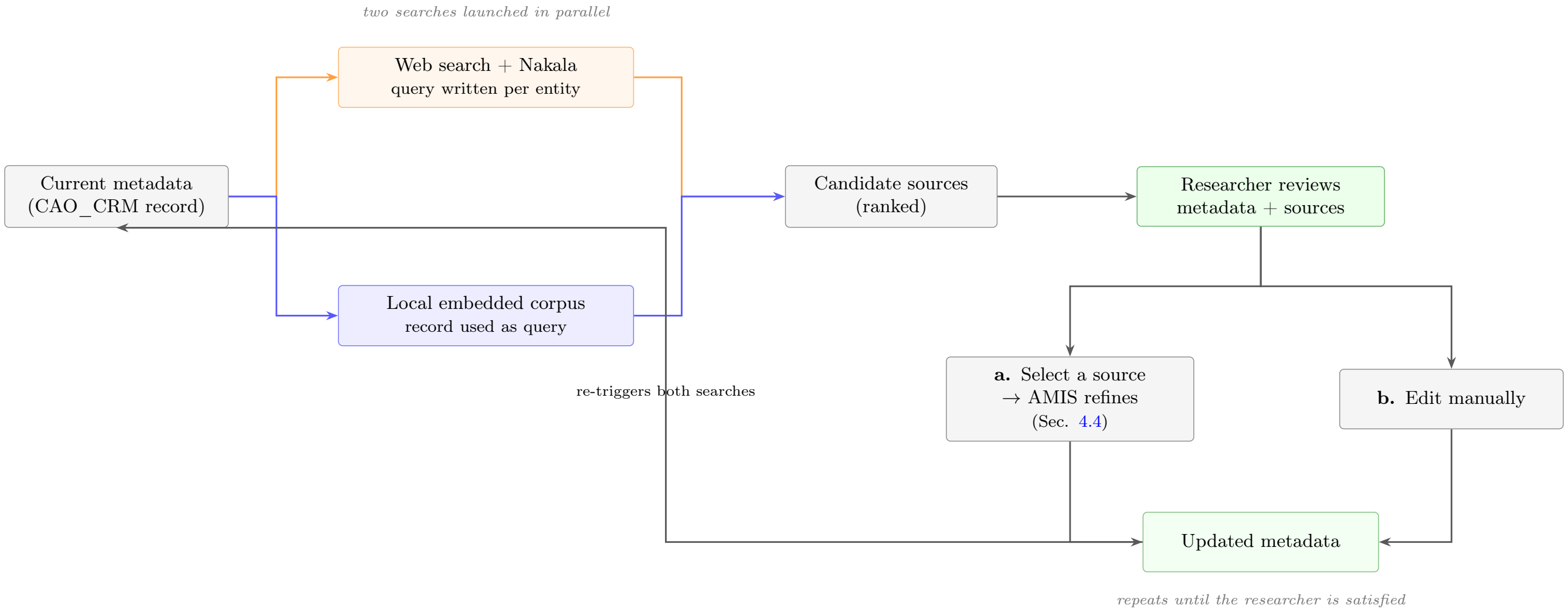
\begin{figure*}[!t]
\centering
\resizebox{\textwidth}{!}{%
\begin{tikzpicture}[
    font=\small, x=1mm, y=1mm,
    rec/.style={draw, rounded corners=2pt, align=center, inner sep=5pt,
                minimum height=10mm, fill=black!4, draw=black!45},
    web/.style={rec, fill=orange!7, draw=orange!60},
    loc/.style={rec, fill=blue!7, draw=blue!55},
    usr/.style={rec, fill=green!8, draw=green!50!black!60},
    upd/.style={rec, fill=green!5, draw=green!50!black!50},
    arw/.style={-{Stealth[length=2mm]}, thick, draw=orange!75},
    arl/.style={-{Stealth[length=2mm]}, thick, draw=blue!65},
    ar/.style={-{Stealth[length=2mm]}, thick, draw=black!65},
    lbl/.style={font=\scriptsize, inner sep=2pt},
    note/.style={font=\scriptsize\itshape, text=black!55, align=center, inner sep=2pt},
]

\node[rec, text width=34mm] (rec) at (0,0) {Current metadata\\(CAO\_CRM record)};

\node[web, text width=46mm] (web) at (62,20)  {Web search + Nakala\\\footnotesize query written per entity};
\node[loc, text width=46mm] (loc) at (62,-20) {Local embedded corpus\\\footnotesize record used as query};
\node[note, anchor=south] at (62,29) {two searches launched in parallel};

\draw[arw] (rec.east) -- ++(8,0) |- (web.west);
\draw[arl] (rec.east) -- ++(8,0) |- (loc.west);

\node[rec, text width=32mm] (sugg) at (130,0) {Candidate sources\\(ranked)};
\draw[arw] (web.east) -- ++(8,0) |- (sugg.west);
\draw[arl] (loc.east) -- ++(8,0) |- (sugg.west);

\node[usr, text width=38mm] (user) at (192,0) {Researcher reviews\\metadata + sources};
\draw[ar] (sugg) -- (user);

\node[rec, text width=38mm] (sel) at (160,-34) {\textbf{a.} Select a source\\$\rightarrow$ AMIS refines\\\footnotesize (Sec. \ref{sec:prompting})};
\node[rec, text width=34mm] (man) at (224,-34) {\textbf{b.} Edit manually};

\draw[ar] (user.south) -- ++(0,-10) -| (sel.north);
\draw[ar] (user.south) -- ++(0,-10) -| (man.north);

\node[upd, text width=36mm] (upd) at (192,-58) {Updated metadata};
\draw[ar] (sel.south) |- (upd.west);
\draw[ar] (man.south) |- (upd.east);

\draw[ar] (upd.west) -- ++(-80,0) |- node[lbl, pos=0.22, above] {re-triggers both searches} (rec.south);
\node[note, anchor=north] at (192,-66) {repeats until the researcher is satisfied};
\end{tikzpicture}}
\caption{The enrichment loop.}
\label{fig:retrieval}
\end{figure*}

A document rarely carries all the metadata that describes it, so consulting external sources is not an optional step, and it is usually done by hand.
AMIS aims to offload this task from the researcher: it performs all the needed searches and leaves the decision-making process to the researcher.
Retrieval is triggered after the first extraction described in Section~\ref{sec:reasoning}, and again after every
modification the researcher makes to the metadata, since an edited field changes what the system should be looking for.
At each trigger AMIS launches \textbf{two searches in parallel}, as shown in Figure~\ref{fig:retrieval}.

\begin{enumerate}
  \item \textbf{Open search, over the web and repositories such as Nakala.} For each semantic entity, AMIS uses an LLM
to generate a search query from the metadata already extracted. It then issues the query to a general web search engine and to the Nakala API.
The results are a set of candidate sources and URLs from the web and from repositories.
  \item \textbf{The local corpus.} In parallel, the same record of each semantic entity is submitted to a locally embedded corpus of
scholarly documents, assembled by the team and continuously growing. The retrieval architecture is a
conventional hybrid RAG pipeline; more details are given in Appendix~\ref{app:rag}. Each search returns a set of ranked candidate documents.
\end{enumerate}

After both searches have completed, the researcher is presented with the draft metadata and the candidate sources, with two complementary actions available:
\begin{itemize}
  \item \textbf{Select a source.} The researcher may select one of the candidate sources and ask AMIS to rely on it to improve the metadata of a particular entity.
  \item \textbf{Edit a field manually.} The researcher may edit any value directly, correcting an error or filling a field, and thereby trigger a new search and a refresh of the candidate sources.
\end{itemize}

This process repeats until the researcher considers the description complete, faithfully respecting the researcher's decisions.

As for the choice of the two types of search, the local corpus is fast and reproducible, but limited in terms of coverage.
Meanwhile, the web, Nakala and other repositories are by nature massive in terms of coverage and can reach material that no curated corpus anticipated, but they lack reproducibility.
AMIS incorporates both, satisfying the researcher's need for both speed and reach.

\subsection{LLM prompting}\label{sec:prompting}
In Section~\ref{sec:reasoning} we described the traversal, which determines \emph{what} is asked and in which order.
In this section we describe \emph{how} each question is actually put to the model.

\textbf{Granularity.} The literature sits at two extremes. One prompt or call per
metadata field~\cite{busch2025exploring}: the task is narrow and unambiguous, but the number of calls
grows with the schema and each call loses the context of neighbouring fields~\cite{loem2025joint}.
Whole-schema prompting returns the entire record in a single call~\cite{alyafeai2025mole,arda2026croissantminer}: it is cheap and keeps the whole document 
in view, but the call carries too many heterogeneous demands at once and the model starts filling a field with a value
belonging to a neighbouring one, a behaviour particularly observed when using smaller models. AMIS relies on the CAO-CRM structure and uses \textbf{one prompt per (entity, category) pair}.
CAO\_CRM already partitions the metadata of each entity into different categories (Section~\ref{sec:background}), so the pair is coherent by construction.
AMIS is thus able to keep the prompt narrow and unambiguous, while still preserving the context of neighbouring fields.

\textbf{Structure of a prompt.} All prompts are generated from a single template, following prompt engineering best practices to ensure consistency and eliminate drift.
Listing~\ref{lst:prompt} shows the template used by AMIS.

\begin{figure}[tbp]
\begin{lstlisting}[style=promptstyle, caption={Template of an AMIS extraction prompt.}, label={lst:prompt}, captionpos=b]
<ROLE>                     # persona matching the entity

THIS TURN DESCRIBES: <ENTITY>
Every key you return describes it.
WHERE THE REST OF THE RECORD GOES (other turns ask for these):
  - <NEIGHBOUR ENTITY>: <ITS FIELD PREFIX>
  ...

WHAT THIS ENTITY IS (<CAO_CRM CLASS>)
<OPERATIONAL DEFINITION>
Test: <DISCRIMINATING TEST>

TASK
<WHAT TO PRODUCE FOR THIS (ENTITY, CATEGORY) PAIR>

FIELDS TO EXTRACT
  - <FIELD ID> (<LABEL>): <SINGLE STRING | ARRAY OF STRINGS>
  ...
  Index alignment: <ALIGNED FIELD GROUPS>

{ CONTROLLED VOCABULARY                 # if a field takes one
  - <FIELD ID>: <CLOSED | PREFERRED> list: <TERMS> }

EXTRACTION RULES
  - <RULE SPECIFIC TO THIS CALL>
  ...

{ DATE FORMAT + CHRONOLOGY              # if the call holds a date
  <ISO 8601 / EDTF CONVENTIONS>
  CHRONOLOGICAL CHAIN OF THIS RECORD
    <EARLIER DATE> = <VALUE> (established)
    <THIS DATE>    = ? (you are establishing this now)
    bounds: not earlier than <LOWER>, not later than <UPPER> }

OUTPUT LANGUAGE
<VALUES STAY IN THE LANGUAGE OF THE SOURCE>

INFERENCE POLICY
<WHAT MAY BE CONCLUDED BEYOND WHAT IS WRITTEN>

WORKED EXAMPLE (a different document, for calibration only)
Source text: <REFERENCE DOCUMENT, THE SAME FOR EVERY CALL>
Correct answer for THIS turn: <ANSWER FOR THIS (ENTITY, CATEGORY) PAIR>
Where the other values went: <FIELD> -> <THE ENTITY THAT OWNS IT>

SOURCE OF TRUTH
<WHICH TEXT IS EVIDENCE, AND WHICH LOOKS LIKE IT BUT IS NOT>

OUTPUT
One JSON object; keys are exactly: <FIELD IDS>
A field that cannot be determined is omitted, never filled with a
value meaning "absent".

SOURCE TEXT
<DOCUMENT TEXT>
\end{lstlisting}
\end{figure}

\textbf{Chronological constraints as prompt material.} Given the traversal order and the chronological nature of CAO\_CRM,
the model is asked explicitly to establish dates in a sequence that respects the temporal order of the events they describe.
This allows us to inject chronological constraints into the prompt, which the model can use to avoid producing hallucinated and impossible dates.

\textbf{Extraction prompts and refinement prompts.} During extraction, the model only sees the text of the document and the task is to extract information.
During refinement, on the other hand, the model takes the metadata produced for a given entity together with the text of the
candidate source chosen by the researcher, and the task is to refine the information by comparing and arbitrating.

In both cases the prompt template is similar, with the following differences, compared to the template in Listing~\ref{lst:prompt}, needed to adapt the prompt to the refinement task:

\begin{enumerate}
  \item \texttt{CURRENT VALUES} replaces \texttt{EXTRACTION RULES}, listing the extracted values and
marking empty fields, because refinement may consist in completing or in revising fields and the LLM needs to be guided accordingly.
  \item \texttt{RELEVANCE GUARD} requires the model to check that the source describes the same object, so as to avoid losing information because of an irrelevant external source.
  \item \texttt{ARBITRATION RULES} explicitly guides the model to \emph{fill} an empty field,
\emph{keep} a confirmed one, \emph{refine} it if confident, and \emph{retain} the
document's value where the external source contradicts it.
  \item \texttt{SOURCE OF TRUTH}: in addition to the document, the candidate source text is added as evidence for the model to use.
\end{enumerate}

\section{Experiments}\label{sec:experiments}
\subsection{Datasets, environment and metrics}\label{sec:datasets}

\subsubsection{Corpus}
AMIS is evaluated on 90 digitised heritage documents in three languages; Table~\ref{tab:corpus} summarises its composition.
The corpus contains a wide variety of literary texts from different time periods and mixes documents digitised from a physical
original with born-digital scholarly editions.
This allows us to evaluate the system in different scenarios, from a clean plain-text transcription to a noisy OCR of page images.

\begin{table}[H]
\centering
\small
\caption{Composition of the evaluation corpus (90 documents).}
\label{tab:corpus}
\begin{tabular}{@{}llr@{}}
\toprule
\multicolumn{2}{@{}l}{\textbf{Language}} & \textbf{Docs} \\
\midrule
\multicolumn{2}{@{}l}{French}   & 25 \\
\multicolumn{2}{@{}l}{Spanish}  & 25 \\
\multicolumn{2}{@{}l}{Romanian} & 40 \\
\midrule
\multirow{6}{*}{\textbf{Period}}
 & 16th century      & 3  \\
 & 17th century      & 2  \\
 & 18th century      & 2  \\
 & 19th century      & 23 \\
 & 20th century      & 30 \\
 & 2000 onwards      & 18 \\
\midrule
\multirow{4}{*}{\textbf{Carrier}}
 & Printed edition          & $\sim$60 \\
 & Periodical issue         & $\sim$7  \\
 & Born-digital edition     & few      \\
 & Musical score            & 1        \\
\midrule
\multirow{3}{*}{\textbf{Input}}
 & Plain-text transcription & 25 \\
 & OCR of scanned PDF       & 55 \\
 & OCR of page images       & 10 \\
\bottomrule
\end{tabular}
\end{table}

\textit{Note: the OCR was not performed by AMIS. During the evaluation, AMIS only received the text, which allowed us to assess performance without OCR noise.}

\subsubsection{Environment}
AMIS was developed as a web application, which makes it accessible to the research community
without any requirement other than a web browser.
The code is written mainly in TypeScript, and the LLMs used are deployed with Ollama~\cite{ollama2024} on a local server with two Nvidia GPUs.

For these experiments, we used the llama3.3:70B model for the extraction, search query generation, external source parsing and refinement tasks. As a vision model we used Qwen3-vl:32B.

\subsubsection{Metrics}

Given $n$, the number of validated fields:
\begin{itemize}
  \item $n_{\mathrm{ok}}$ is the number of fields the extraction alone got right.
  \item $n_{\mathrm{rag}}$ is the number of fields completed by RAG.
  \item $n_{\mathrm{fix}}$ is the number of fields corrected by RAG.
  \item $n_{\mathrm{man}}$ is the number of fields completed manually by the researcher.
\end{itemize}
The metrics used in the evaluation of AMIS are summarised in Table~\ref{tab:metrics}.

\begin{table}[H]
\centering
\small
\caption{Evaluation metrics. M1--M5 are computed over the $n$ validated non-empty fields, M6 over the
documents.}
\label{tab:metrics}
\begin{tabular}{@{}ll l@{}}
\toprule
\textbf{\#} & \textbf{Metric} & \\
\midrule
M1  & Extraction accuracy   & $n_{\mathrm{ok}} / n$ \\
M1b & Extraction precision  & restricted to $e \neq \varnothing$ \\
M2  & AMIS final accuracy   & $\text{M1} + \Delta_{\mathrm{RAG}}$ \\
\midrule
M3  & Completed by RAG      & $n_{\mathrm{rag}} / n$ \\
M4  & Corrected by RAG      & $n_{\mathrm{fix}} / n$ \\
M5  & Completed manually    & $n_{\mathrm{man}} / n$ \\
\midrule
M6  & Avg.\ RAG calls       & per document \\
\bottomrule
\end{tabular}
\end{table}

\subsection{Results analysis}\label{sec:results}

\begin{figure*}[!t]
\centering
\includegraphics[width=\textwidth]{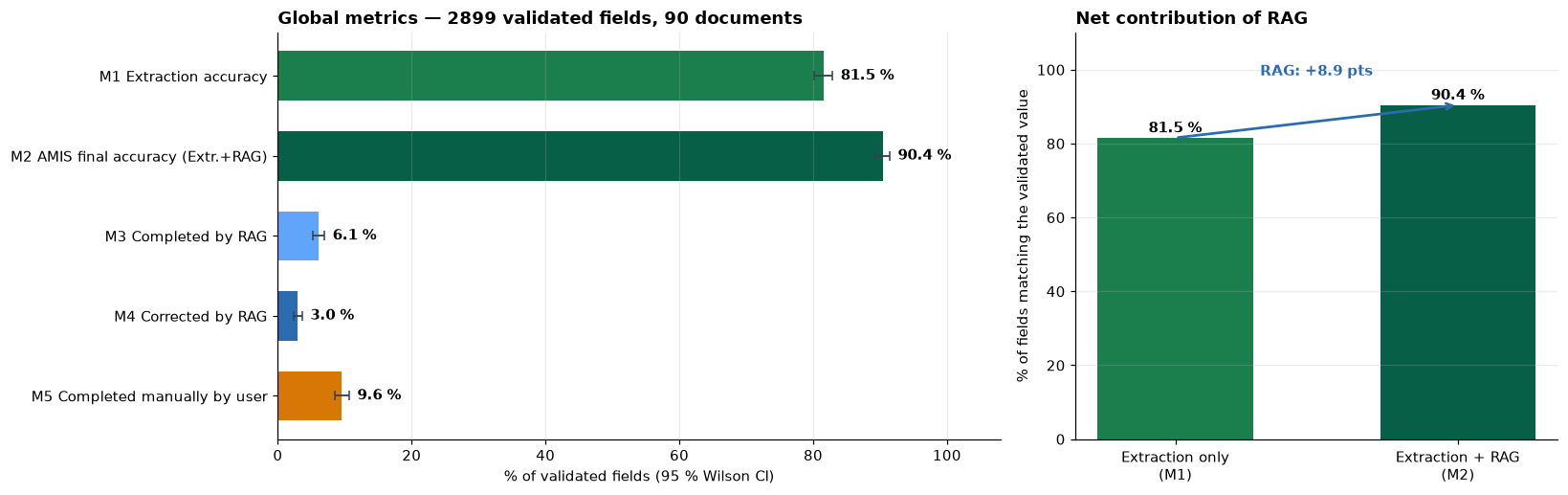}
\caption{Overall performance of AMIS.}
\label{fig:global}
\end{figure*}

\begin{figure}[!t]
\centering
\includegraphics[width=\columnwidth]{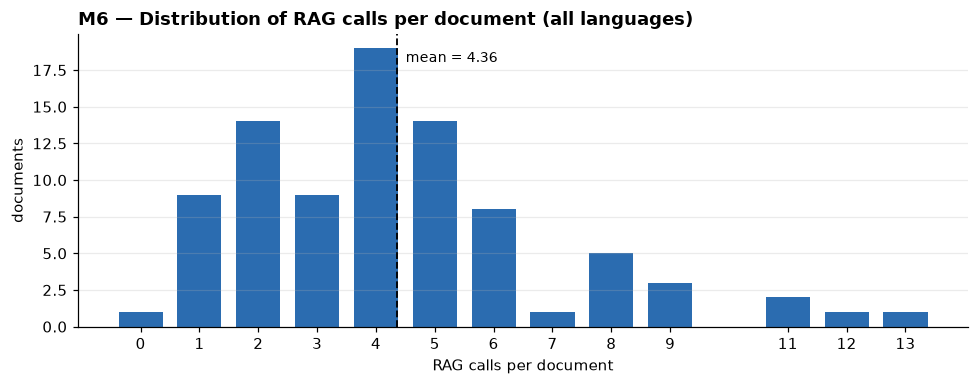}
\caption{Overall number of RAG calls per document.}
\label{fig:global_rag}
\end{figure}

\textbf{Overall performance.} Figure~\ref{fig:global} reports the performance metrics on the overall dataset.
Based on the results, the extraction alone produces the validated value for 81.5\% of fields (M1); adding the retrieval layer raises this to 90.4\%
(M2), a net contribution of $\Delta_{\mathrm{RAG}} = 8.9\%$, with the remaining 9.6\% of fields completed manually by the researcher (M5).

As a first observation, the extraction is already strong, with 81.5\% accuracy while relying only on a relatively small open-weight model, which shows how
much the ontology integration contributes by providing rich context and guidelines.
As for the roughly 19\% of the fields that were not produced during the first extraction, AMIS assisted the researcher by splitting the workload almost evenly,
with 8.9\% and 9.6\% of the fields completed by retrieval and manually, respectively.

These results show that AMIS is able to fulfil its role as an assistant and to reduce the workload of the researcher significantly, while still keeping the
researcher in control of the final metadata.

Secondly, based on the results in Figure~\ref{fig:global}, we notice that the researcher used the external sources proposed by AMIS
for two complementary tasks: completing 6\% of the missing metadata and correcting 3\% of the metadata, which brings the direct contribution of AMIS to 90.4\%.
Roughly nine fields in ten therefore reach their final value without manual intervention, at the modest cost of 4.36 retrieval calls per document on average (M6), chosen by the researcher.

\begin{figure*}[!t]
\centering
\includegraphics[width=\textwidth]{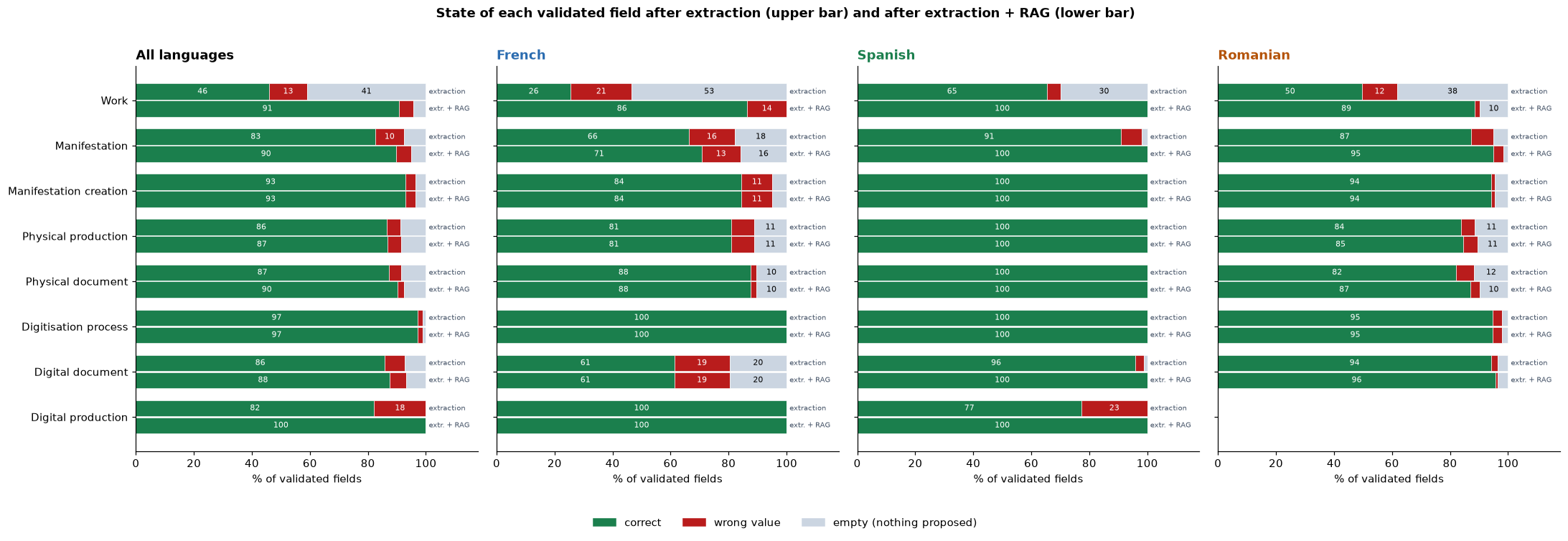}
\caption{Validated fields after extraction (upper bar) and after extraction + RAG (lower
bar), per semantic entity and per language.}
\label{fig:perentity}
\end{figure*}

The results in Figure~\ref{fig:perentity} show the performance of AMIS for each semantic entity, before and after enrichment.
We notice that the entities describing the object provided to AMIS are extracted almost perfectly from
the document itself: 97\% for the digitisation process, 93\% for the manifestation creation, 87\% for the
physical document, and 86\% for physical production and for the digital document.
For these entities, the metadata is usually present in the object itself. The pattern after enrichment confirms this, because its impact is not
significant (at most 3\%): no external source can know the digitisation process or the condition of the physical copy
that was scanned and provided to AMIS.
For these entities, either the metadata is present in the document or it has to be filled in by the researcher; in both cases it is not costly, since it does not depend on external sources.

As for the \textbf{Work} entity, the results show that it behaves in the opposite way.
Extraction alone provided only 46\% of its fields, and 41\% of the Work
fields are left \emph{empty} against 13\% that are wrong.
This can easily be explained by the properties of this entity: a title page does not state its author's birthplace, dates or literary movement.
After enrichment the entity reaches 91\%, a gain of 45\%, which indicates that for this entity recourse to
external sources is mandatory. The size of the gain shows that AMIS is capable of offloading that task from the researcher.

The results presented above confirm the assumption made in Section~\ref{sec:intro}, emphasising that neither the document itself nor external sources alone are capable of providing a comprehensive description of the document.
Both are necessary, and these results demonstrate that AMIS is capable of performing both tasks without relying on expensive commercial LLMs.

The key components introduced to achieve these results are: (i) the integration of CAO\_CRM at a deeper level than simply using a list of metadata;
and (ii) the identification and retrieval of external sources.
Both have proven to be highly impactful when needed by AMIS.

\begin{figure*}[!t]
\centering
\includegraphics[width=0.96\textwidth]{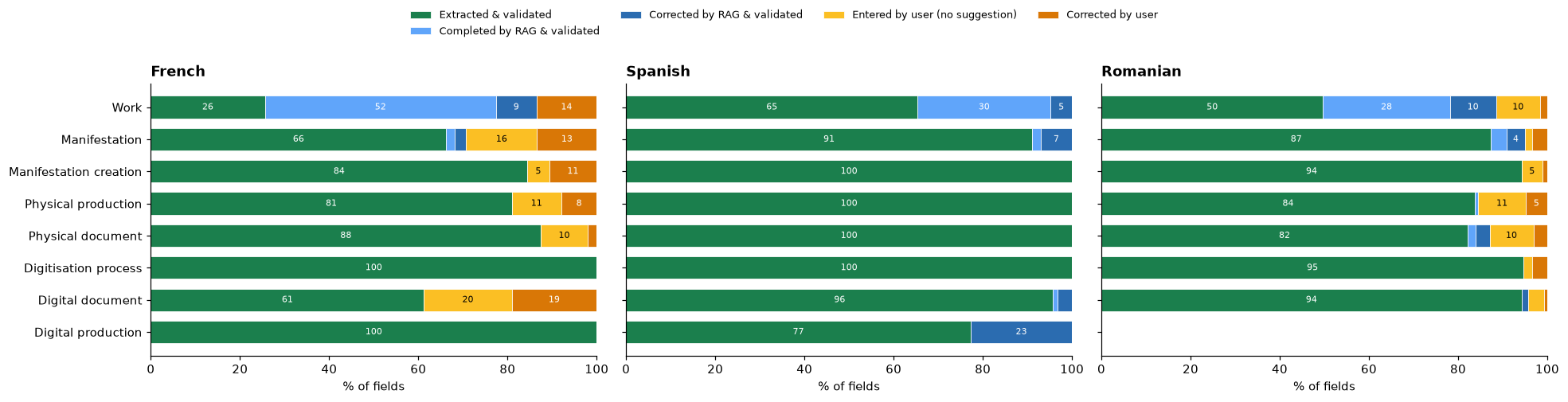}
\caption{Detailed provenance of each validated field per semantic entity, for each language subcorpus.}
\label{fig:perlang}
\end{figure*}

\textbf{Robustness across languages and inputs.} Figure~\ref{fig:perlang} shows the results broken down by language
and by semantic entity. It also gives more details about the provenance of the metadata.
Some of the patterns and similarities visible in the previous figures are still present, such as the \emph{Work} entity being the one most improved by enrichment,
but the most interesting aspects are the differences.

AMIS performed the strongest on the Spanish corpus, where 92\% of
fields are extracted and validated directly, followed by Romanian at 84\%, while French trails at 66\%.

All the documents used in the test have good OCR, so the explanation for these differences narrows down to two main points:
\begin{enumerate}
  \item The material or the content of the documents. Compared to the others, the French subcorpus is the oldest, spanning the 16th and 17th centuries, whose title pages follow no modern
convention. Moreover, several of its documents are theatrical or musical items whose structure departs from the book model.
The LLM therefore lacks sufficient knowledge to identify properly the structure and the text from which the metadata should be extracted. This also explains why it is the only subcorpus where user corrections (12\%) exceed user completions (10\%).
  \item The experiments on each subcorpus were carried out by a different researcher, and since AMIS only assists, the decision to complete a field by hand or to use an external source is up to the user,
  which may lead to different results.

\end{enumerate}

\begin{figure}[H]
\centering
\includegraphics[width=\columnwidth]{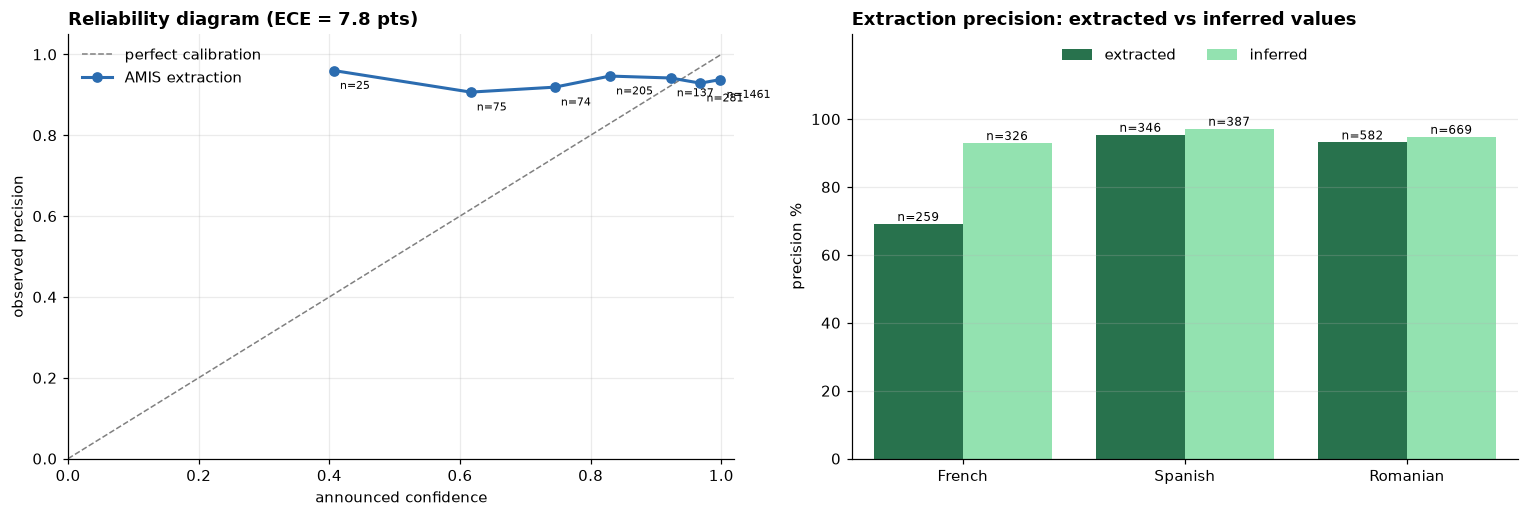}
\caption{Left: reliability diagram of the announced confidence. Right: precision of
values extracted verbatim against that of values inferred by the model.}
\label{fig:calibration}
\end{figure}

\textbf{Calibration.} The left plot of Figure~\ref{fig:calibration} shows the confidence AMIS reports alongside the observed precision
value. The reliability curve lies \emph{above} the diagonal across the entire range, meaning that the system is systematically under-confident.
Observed precision never falls below 0.90, even when the model announced 0.41.
The model used (llama3.3:70b) is therefore very unreliable in the confidence it reports, even though it performs very well.
We tested it with prompts simpler than our template (Listing~\ref{lst:prompt}), and the confidence was more reliable.
A possible explanation is that, given the complexity of the prompt, the LLM is not confident in its response.
These values will therefore not be presented to the users, but they would be more useful internally, for ranking candidate sources.

\textbf{Extracted versus inferred values.} The right-hand barplot of Figure~\ref{fig:calibration} compares the precision of
values the model copied verbatim from the source with values it \emph{inferred} one step beyond the text, which the policy stated in the prompts (see Section~\ref{sec:prompting}) explicitly authorises.
The result runs against the intuition that inference is the riskier operation: inferred values match or exceed verbatim
precision on all three subcorpora, at 93\% against 69\% on French, 97\% against 95\% on Spanish, and 95\%
against 94\% on Romanian.

This result further shows the impact of fully integrating an ontology into the LLM, as it shows that providing a model with a formal definition of what it is expected to identify does more than simply structure its output;
it guides the model towards the right answers, even when dealing with texts that offer little explicit guidance.
In AMIS, the ontology is therefore not only a schema that the pipeline populates at the final stage.
Rather, it provides the foundation that helps the model produce correct inferences without relying on explicit evidence.

\section{Conclusion}\label{sec:conclusion}
We presented AMIS, an assistant for creating FAIR metadata for digitised heritage documents. The
originality of our solution comes from the use of an ontology, not only to define the list of metadata, but
also to guide the reasoning of the LLM, thus improving its accuracy, reducing hallucinations and providing
a richer context and clearer instructions. Based on our experiments, ontology-guided extraction reaches
81.5\% accuracy with a small open-weight model, and retrieval raises this to 90.4\%. In future work, we
will extend the corpus and the evaluation to further languages and archives, and calibrate the confidence
model so that its scores can be surfaced to users.

\appendix
\section{Local corpus: implementation}\label{app:rag}
This appendix records the standard retrieval implementation referred to in Section~\ref{sec:rag}. Nothing
in it is novel; it is given so that the configuration is reproducible.

\textbf{Corpus.} The corpus currently holds 13{,}652 documents (74\,MB of plain text) crawled from six
scholarly sites spanning Italian, Spanish, Romanian and English (digital libraries, bibliographic
databases of early-modern women writers, library collection descriptions and a Dublin Core repository),
and is extended as further sources are ingested.

\textbf{Document format and chunking.} Each document is stored as a field block followed by a body, the
field labels being aligned to the CAO\_CRM term identifiers used by the extraction prompts. The median
document is about 600 tokens and 87\% of the corpus fits whole within one embedding window, so documents
below that threshold are indexed whole; longer ones keep the field block intact and split only the body,
each resulting window being prefixed with the complete field block. The field block is never split, so
every chunk retains the identity of the record it belongs to. The corpus yields 21{,}968 chunks.

\textbf{Normalisation.} A normalisation layer reconciles the forms in which catalogues and prose write the
same fact: ISBN-10 and ISBN-13 are reduced to a common form, resolver prefixes are stripped from DOIs and
handles, personal names are folded and indexed in both direct and inverted order, and dates written in
several languages are reduced to a year and an ISO form. Identifier extraction is deliberately
conservative, since a false positive triggers a path that skips ranking entirely.

\textbf{Retrieval.} A request proceeds in six stages. The record is \emph{planned} into three query forms:
a natural-language string, a set of normalised identifier keys and a set of name variants. An
\emph{identifier fast path} short-circuits the pipeline when an exact ISBN, DOI or handle matches, since if
the identifier agrees the record is about this object and no similarity measure can improve on that.
Otherwise the request is \emph{routed} to the sources that can plausibly answer for the entity at hand:
asking a DOI registry for an author's birthplace cannot win, and only consumes a slot that a plausible candidate
could have used. Dense and lexical retrieval are run against each routed source and fused by reciprocal
rank fusion, ranks being combined rather than scores because cosine similarity and lexical scores share no
units. Surviving chunks are \emph{deduplicated} to the best chunk per document, and a cross-encoder finally
\emph{reranks} all remaining candidates in a single pass.

\textbf{Why reranking is structural.} Each source is indexed separately and so scores against its own
corpus statistics: a given similarity value in a 35-document English collection and the same value in a
Spanish catalogue of several hundred records are not comparable quantities, and merging the sources by raw
score silently favours whichever index is smallest and most homogeneous. A cross-encoder reads query and
candidate together and emits an absolute relevance score, which restores comparability across separately
calibrated indexes. A consequence is that the rerank score is meaningful to display: it orders the
suggestions shown to the researcher and labels their relevance honestly.

\bibliographystyle{alpha}
\bibliography{main}
\end{document}